\documentclass[aip,
 amsmath,amssymb,
reprint,% onecolumn %%%%% Comment onecolumn to override one column format %%%%%%%
]{revtex4-1}

\usepackage{graphicx}% Include figure files
\usepackage{dcolumn}% Align table columns on decimal point
\usepackage{bm}% bold math
\usepackage[utf8]{inputenc}
\usepackage[T1]{fontenc}
\usepackage{mathptmx}
\usepackage{etoolbox}
\usepackage{xcolor}
\usepackage[version=3]{mhchem}

\usepackage{textcomp}
\usepackage{hyperref}

\newcommand{\singlet}{$^1\Sigma_\text{g}^+$}
\newcommand{\triplet}{$^3\Sigma_\text{u}^+$}

\newcommand{\cost}{\ensuremath{\langle\cos^2\theta_\text{2D}\rangle}}

\newlength{\figwidth}
\newlength{\figwidthwide}
\let\orgautoref\autoref
\providecommand{\Autoref}{%
  \def\equationautorefname{Equation}%
  \def\figureautorefname{Figure}%
  \def\subfigureautorefname{Figure}%
  \orgautoref}
\renewcommand{\autoref}{%
  \def\equationautorefname{Eq.}%
  \def\figureautorefname{Fig.}%
  \def\subfigureautorefname{Fig.}%
  \orgautoref}
\makeatletter
\def\@email#1#2{%
 \endgroup
 \patchcmd{\titleblock@produce}
  {\frontmatter@RRAPformat}
  {\frontmatter@RRAPformat{\produce@RRAP{*#1\href{mailto:#2}{#2}}}\frontmatter@RRAPformat}
  {}{}
}%
\makeatother
\begin{document}

\preprint{AIP/123-QED}

\title[Strong laser-induced alignment and rotational thermometry of alkali dimers on helium nanodroplets]{Strong laser-induced alignment and rotational thermometry of alkali dimers on helium nanodroplets}
\author{Emil Hansen}
\affiliation{Department of Physics and Astronomy, Aarhus University, Ny Munkegade 120, DK-8000 Aarhus C, Denmark}
\author{Henrik H. Kristensen}
\altaffiliation[Present address: ]{Niels Bohr Institute, University of Copenhagen,
Blegdamsvej 17, DK-2100 Copenhagen, Denmark}
\affiliation{Department of Chemistry, Aarhus University, Langelandsgade 140, DK-8000 Aarhus C, Denmark}
\author{Lorenz Kranabetter}
\affiliation{Department of Chemistry, Aarhus University, Langelandsgade 140, DK-8000 Aarhus C, Denmark}
\author{Jeppe Kj{\ae}degaard Christensen}
\affiliation{Department of Chemistry, Aarhus University, Langelandsgade 140, DK-8000 Aarhus C, Denmark}
\author{Henrik Stapelfeldt}%
\affiliation{Department of Chemistry, Aarhus University, Langelandsgade 140, DK-8000 Aarhus C, Denmark}
\email{henriks@chem.au.dk}

\date{\today}% It is always \today, today,

\begin{abstract}
  Alkali dimers, \ce{Ak2}, residing on the surface of helium nanodroplets are aligned by a 200 ps long laser pulse. The time-dependent degree of alignment, characterized by $\langle\cos^2\theta_\text{2D}\rangle$ through Coulomb explosion, follows the envelope of the pulse and reaches a maximum at the peak of the pulse. A high degree of alignment is observed already at modest peak intensities due to the large polarizabilities of the alkali dimers.  Notably, for \ce{Li2}(\triplet) $\langle\cos^2\theta_\text{2D}\rangle$ reaches a maximum value 0.93 at $I_0 = 2.2\times10^{10}$ W/cm$^2$. Computationally, we determine $\langle\cos^2\theta_\text{2D}\rangle$(t) by solving the time-dependent rotational Schrödinger equation, including an effective potential for the \ce{Ak2}-He droplet interaction. For \ce{Li2}(\triplet), \ce{Na2}(\triplet), \ce{Na2}(\singlet), and \ce{K2}(\triplet), the simulated and measured $\langle\cos^2\theta_\text{2D}\rangle$(t) are in very good agreement. For \ce{K2}(\singlet), \ce{Rb2}(\triplet) and \ce{Rb2}(\singlet), the experimental $\langle\cos^2\theta_\text{2D}\rangle$(t) falls below the simulated one, an observation we ascribe to dissociation of some of the dimers due to resonant two-photon absorption from the alignment pulse. Furthermore, we measure the highest degree of alignment as a function of intensity. Comparison to the calculated results enables determination of the rotational temperature of the dimers. For \ce{Li2}(\triplet), \ce{K2}(\triplet), \ce{Na2}(\triplet) and \ce{Na2}(\singlet), we find $0.40\pm0.04$ K, $0.40\pm0.03$ K, $0.36\pm0.04$ K and $0.4\pm0.1$ K, respectively. This shows that the surface-located dimers, like species in the interior, are cooled to the 0.37 K temperature of the droplets.
\end{abstract}

\maketitle

\section{\label{introduction} Introduction}
When molecules in the gas phase are irradiated by a moderately intense laser pulse, their axes can be confined 
to space-fixed axes defined by the polarization state of the laser pulse. This process is referred to as 
laser-induced molecular alignment~\cite{stapelfeldt2003colloquium,seideman_nonadiabatic_2005,ohshima_coherent_2010,fleischer_molecular_2012,koch_quantum_2019}. 
An important parameter for its efficiency, i.e. for how high a degree of alignment that can be obtained, is the 
temperature of the molecules. In general, the degree of alignment increases when the temperature decreases, demonstrated in many 
theoretical and experimental works~\cite{seideman_dynamics_2001,torres_dynamics_2005,kumarappan_role_2006}. 
In practice, molecular beams from supersonic expansions have been widely used to bring the temperature down to a 
few K, which is sufficient to enable e.g. strong one-dimensional alignment, where the most polarizable molecular 
axis is confined to the polarization axis of a linearly polarized laser pulse. In addition, for certain polar 
molecules, the selection of a single or a few rotational quantum states, achieved through electrostatic deflection or focusing 
techniques, made it possible to create exceptionally high degrees of alignment~\cite{ghafur_impulsive_2009,holmegaard_laser-induced_2009,karamatskos_molecular_2019}. 
This was demonstrated both in the adiabatic and nonadiabatic regime, where the duration of the laser pulse is 
larger or much shorter, respectively, than the inherent rotational periods of the molecule.

An alternative method for lowering the temperature of molecules is to embed them in helium nanodroplets~\cite{toennies2004superfluid,choi_infrared_2006}. Here, they thermalize to the 0.37 K temperature of the droplet and exhibit rotational spectra similar 
to gas-phase molecules although with different rotational constants due to a solvation shell of helium atoms 
corotating with the molecule~\cite{kwon_quantum_2000}. It was demonstrated that the alignment methods developed for
 isolated molecules can be transferred to molecules embedded in the interior of helium droplets~\cite{pentlehner_impulsive_2013,chatterley_rotational_2020,qiang_femtosecond_2022,macPhail_2026}. 
 Notably, experiments on adiabatic alignment showed the advantage of the 0.37 K temperature for creating very high 
 degrees of alignment~\cite{pentlehner_laser-induced_2013}, even exceeding what can be obtained for cold molecular 
 beams~\cite{shepperson_strongly_2017}. Furthermore, the ability of helium droplets to host large molecular species
  and complexes~\cite{choi_infrared_2006,yang_helium_2013}, implies that alignment techniques can be applied to, and 
  create strong alignment of, molecular systems going beyond what is normally possible for gas-phase samples in 
  terms of complexity and size~\cite{chatterley_long-lasting_2019}.

Most molecules are stabilized in the interior of the droplets, but some are known to reside at the 
surface~\cite{stienkemeier_laser_1995, higgins_helium_1998, bruhl_triplet_2001, mudrich_formation_2004, lackner_spectroscopy_2013, kristensen2022quantum}, 
in particular alkali dimers and trimers, but also other species~\cite{albrechtsen2026coulomb}. This offers an opportunity to explore laser-induced alignment of molecules on a surface, a phenomenon that had escaped experimental observations until recently, see Refs.~\cite{kranabetter2023nonadiabatic,kristensen2025nonadiabatic}. It was shown  that \ce{Na2}, \ce{K2} and \ce{Rb2}, formed in either the \singlet {} ground state or the first excited \triplet {} state 
on the surface of helium droplets, can be set into rotation by a $\sim$ 1 ps laser pulse, and exhibit both element and 
quantum-state-specific nonadiabatic alignment dynamics. In the current work, we study alignment of alkali dimers 
on the surface of helium droplets induced by a 200 ps laser pulse aiming at entering the adiabatic or near-adiabatic regime. 
Our motivation is threefold. Firstly, adiabatic alignment of molecules on a surface has never been experimentally 
explored before. Secondly, alkali dimers are very polarizable -- for instance, the polarizability anisotropy 
of \ce{Li2}(\triplet)~\cite{ladjimi2024diatomic} is ten times larger than that of \ce{I2}~\cite{Maroulis1997Electrooptical}. This builds the expectation that it should be possible 
to obtain very high degrees of alignment, already at moderate intensities. Thirdly, previous works showed that comparison 
of the measured and calculated intensity-dependent degrees of alignment enables determination of the rotational 
temperature for isolated molecules and for molecules inside helium droplets~\cite{shepperson_strongly_2017,pickering_alignment_2019}. 
We want to investigate if it is possible to extend this method of thermometry to the surface of helium droplets.

\section{\label{Experimental_method} Methods}

\subsection{Experimental setup}
The experimental setup used in this work has been described in detail elsewhere, see Ref. \cite{kristensen2023laser},
so here we will only give a brief overview of the relevant parts. A beam of helium nanodroplets is produced by expanding high-purity helium gas through a cryogenically cooled nozzle (5 $\mu$m diameter, 11 K), providing droplets with an average size of $\sim 10^4$ He atoms~\cite{toennies2004superfluid}.
The subsequently skimmed beam is sent through a pick-up cell, where a gas of Ak atoms (Ak = Li, Na, K or Rb) is present, allowing the droplets to pick up Ak atoms.
The pick-up process is controlled by adjusting the vapor pressure of the gas to favour the formation of Ak$_2$ molecules.
They are predominantly formed in the lowest-lying triplet state (\triplet) and to a lesser extent in the \singlet {} ground state~\cite{toennies2004superfluid,kristensen2022quantum}.
Following the pick-up cell, the droplet beam enters the target region in the center of a standard 3-plate velocity map imaging (VMI) spectrometer \cite{eppink1997velocity},
where it is crossed by two collinear, linearly polarized laser beams; a 1300 nm, $\sim 200$ ps long (FWHM) alignment pulse, and an 800 nm, $50$ fs long probe pulse, sent at variable delay $t$ between -250 and 1250 ps with respect to the peak of the alignment laser pulse.
The horizontally (parallel to the detector plane) polarized alignment pulse is sufficiently intense to induce alignment of the alkali dimers, yet weak enough to avoid multiphoton ionization. The probe pulse, polarized perpendicular to the detector plane, is so intense ($I_0 = 5.0\times10^{13}$ W/cm$^2$), that it doubly ionizes the Ak$_2$ molecules, leading to Coulomb explosion into two \ce{Ak+} ions.
They are projected onto a two-dimensional (2D) detector using the VMI spectrometer, providing quantum-state specific information on the degree of alignment of the Ak$_2$ molecules as a function of the delay,
that is, we may extract the time-dependent degree of alignment for both \ce{Ak2}(\triplet) and \ce{Ak2}(\singlet) by analyzing the angular distributions of the Ak$^+$ ions in the two corresponding Coulomb explosion channels, see \autoref{Results_and_discussion}.
Individual ion hits are captured using a TPX3Cam detector, which provides the time-of-flight (ToF) and 2D velocity of each ion hit, allowing us to construct two-dimensional velocity images of the \ce{Ak+} ions \cite{fisher2016timepixcam,nomerotski2019imaging,zhao2017coincidence,bromberger2022shot}.

\subsection{Modelling}
\label{sec:modelling}
To model the time-dependent degree of alignment, we adopt the approach of Refs. \cite{kristensen2025nonadiabatic,kranabetter2023nonadiabatic}
and model the dynamics of the Ak$_2$ molecules on the surface of the helium droplets as
a gas-phase molecule exposed to an effective mean-field potential that accounts for the confining
effect of the interaction with the helium droplet.
The Hamiltonian is given by
\begin{equation}\label{eq:hamiltonian}
  \hat{\mathcal{H}}(t) = \frac{B\hat{\mathbf{J}}^2}{\hbar^2} -\frac{1}{4}\Delta\alpha \mathcal{E}^2(t) \cos^2\hat{\theta} + \hat{V}_\text{He}(\Theta),
\end{equation}
where $B$ is the rotational constant of the molecule, $\hat{\mathbf{J}}^2$ is the squared angular momentum operator\cite{sakurai2020modern}, $\Delta\alpha$ is the polarizability anisotropy of the molecule,
$\mathcal{E}(t)$ is the time-dependent electric field envelope of the alignment pulse, $\hat{\theta}$ is the angle between the molecular axis and the polarization direction of the alignment pulse,
and $\hat{V}_\text{He}(\Theta)$ is the effective potential describing the interaction with the helium droplet, which depends on the angle $\Theta$ between the molecular axis and the surface normal of the droplet.
More details on the form of the effective potential and the numerical solution can be found in Ref. \cite{kristensen2025nonadiabatic}.

To facilitate comparison between the time-dependent degree of alignment from our experiments and from the model,
we average the simulations over the experimental parameters. Specifically, we average over the initial rotational state distribution of the molecules, determined by a Boltzmann distribution at a given rotational temperature $T_\text{rot}$, with even and odd $J$ quantum states weighted according to the nuclear spin statistics of the molecule~\cite{atkins2011molecular}.
We also average over the focal volume of the alignment pulse (elliptical with width ratios varying between 1:2 and 1:4) weighted by the intensity of the probe pulse,
and finally take into account the relative abundances of different isotopologues of the Ak$_2$ molecules, determined by the natural isotopic abundances of the Ak atoms,
that possess different nuclear spin statistics. For the $B$ constants, we use the values previously determined from Ref.~\cite{kristensen2025nonadiabatic}, and the polarizability anisotropies from Ref. \cite{ladjimi2024diatomic}.
Finally, we average over a Gaussian ensemble of rotational constants centered at $B$ with a width $\Delta B$
to account for inhomogeneous broadening~\cite{kristensen2025nonadiabatic}. 

\section{\label{Results_and_discussion} Results and discussion}

\begin{figure}
  \includegraphics[width=0.48\textwidth]{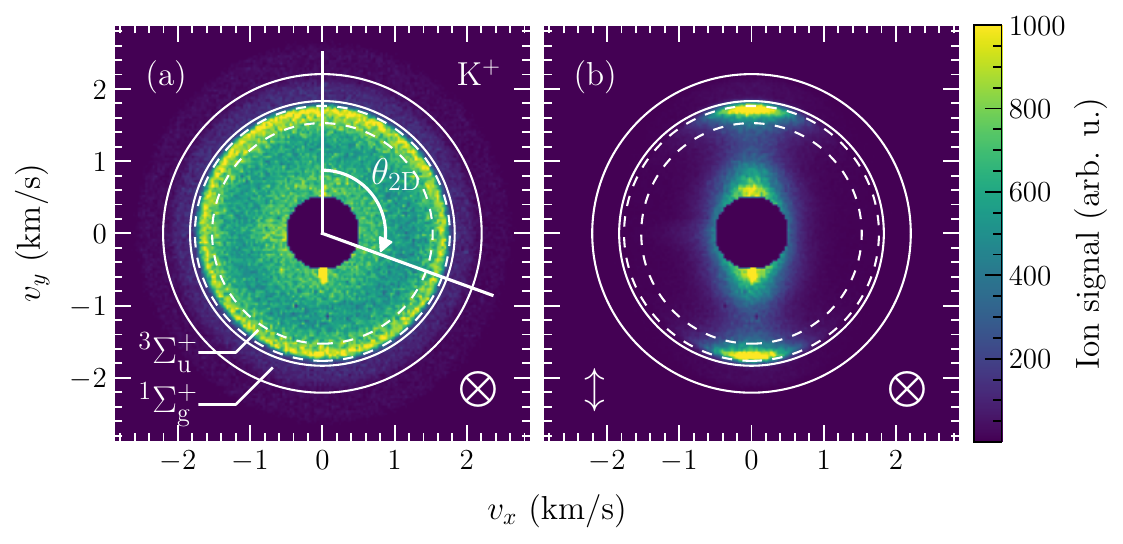}
  \caption{
    2D velocity map images of K$^+$ ions recorded with (a) the probe pulse only and (b) alignment pulse and probe pulse at $t=0$ ps corresponding to the peak of the alignment pulse. The dashed (full) pair of rings mark the region corresponding to ions from Coulomb explosion of K$_2$($^3\Sigma^+_\text{u}$) (K$_2$($^1\Sigma^+_\text{g}$)). Note that due to the different relative abundances, the K$_2$($^1\Sigma^+_\text{g}$) channel is harder to see. The polarization direction of the pump ($\updownarrow$) and probe ($\otimes$) pulses are denoted in the bottom corners of the images. }
    \label{fig:ion_images}
\end{figure}

\Autoref{fig:ion_images} shows two 2D velocity images of \ce{K+} ions obtained when helium droplets doped with potassium are irradiated (a) with the probe pulse only and (b) with the probe pulse synchronized to the peak of the alignment pulse. In accordance with previous studies under similar probe pulse conditions~\cite{kristensen2023laser}, we assign the signal in the radial range between the two dashed annotated rings to \ce{K+} ions from Coulomb explosion of \ce{K2} in the \triplet{}  (\singlet) state. With the probe pulse only, \autoref{fig:ion_images}(a), the image is circularly symmetric, which is the expected result since the dimers should be randomly oriented. When the alignment pulse is included, \autoref{fig:ion_images}(b), the \ce{K+} ions strongly localize along its polarization direction. Similar to previous work on laser-induced alignment of many other molecules, we interpret the localization as the internuclear axis of the dimers being confined along the alignment pulse polarization, i.e. one-dimensional alignment.

To quantify the degree of alignment, we determine $\cos^2\theta_\text{2D}$ for each ion hit on the detector in the \triplet{} and \singlet{} radial ranges. Here, $\theta_{\text{2D}}$ is the angle in the detector plane between the ion hit and the alignment pulse polarization direction, see \autoref{fig:ion_images}(a). The ensemble average, \cost{}, of all \ce{K+} ions in the two radial ranges, provides the quantitative measure for the degree of alignment of the \ce{K2}(\triplet) and \ce{K2}(\singlet) dimers. One correction is, however, needed. Previous studies of laser-induced Coulomb explosion of molecules inside helium showed that the trajectories of the fragment ions are distorted because they scatter on He atoms on their way out of the droplet~\cite{shepperson_strongly_2017}. This non-axial recoil effect can be deconvoluted from the angular distributions of the fragment ions by covariance analysis of the correlation between the ion emission directions, see Ref.~\cite{christensen2016deconvoluting} for details. Although the alkali dimers reside on the droplet surface, the \ce{Ak+} fragment ions still interact with the He atoms during the Coulomb explosion~\cite{albrechtsen_observing_2023} and are therefore influenced by non-axial recoil. Consequently, we applied the method outlined in Ref.~\cite{christensen2016deconvoluting} to correct for this effect.

The main measurements involved recording 2D velocity images of \ce{Li+}, \ce{Na+}, \ce{K+} and \ce{Rb+} ions from helium droplets doped with \ce{Li2}, \ce{Na2}, \ce{K2} and \ce{Rb2}, respectively, over the time-delay range -250 ps $\leq t \leq$ 1250 ps, in steps of $\sim 6.5$ ps. From the velocity images, we determined \cost$(t)$ for the dimers in both the \triplet{} and the \singlet{} states; for \ce{Li2}, however, only in the \triplet{} state, because \ce{Li2} is not formed in the \singlet{} state for the droplet sizes we investigated.

\begin{figure}
  \includegraphics[width=0.5\textwidth]{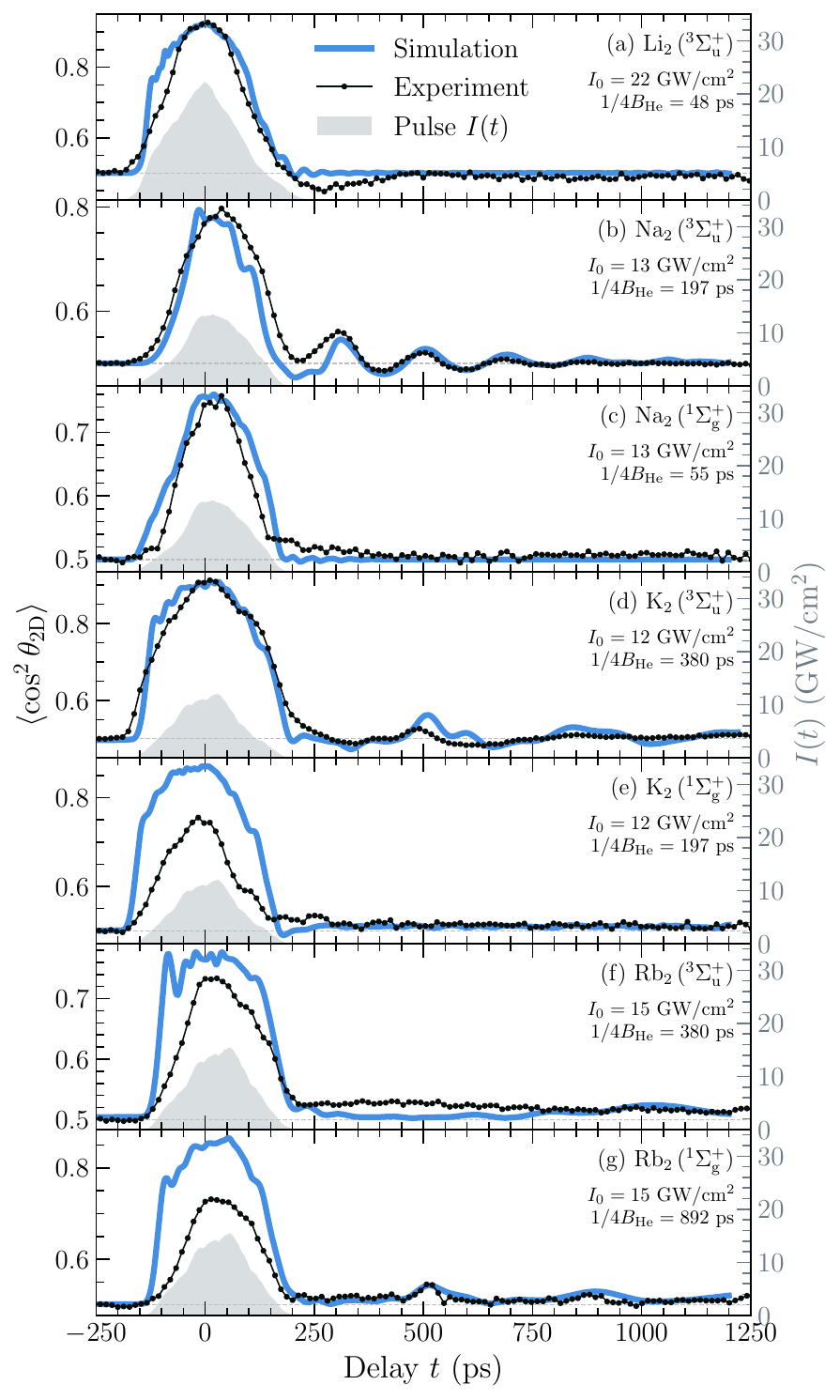}
  \caption{Experimental (black points) and calculated (blue curves) time-dependent degree of alignment $\langle\cos^2\theta_\text{2D}\rangle(t)$ for the seven dimer species studied. The gray-shaded areas, referring to the right $y$-axis, show the intensity profiles of the alignment pulse. The peak intensity of the alignment pulse, $I_\text{0}$, and $1/4B_\text{He}$ are denoted on each panel.}
    \label{fig:traces}
\end{figure}

\Autoref{fig:traces} shows \cost$(t)$ (black points) for the different alkali dimers along with the intensity profile of the alignment pulse. Overall, the alignment dynamics are similar in the seven cases. Prior to the alignment pulse, \cost{} = 0.50, reflecting the initial random orientation of the dimers. As the pulse turns on, \cost{} increases concurrently and reaches its maximum at the time when the pulse peaks. The degree of alignment also follows the intensity profile during the turn-off, and at the end of the pulse, \cost{} has essentially returned to 0.50. For \ce{Na2}(\triplet), \ce{K2}(\triplet) and \ce{Rb2}(\singlet), however, distinct post-pulse dynamics are observed. We return to that below.

To rationalize the experimental findings, we calculated \cost$(t)$ for each of the seven dimer cases using the procedure described in \autoref{sec:modelling}. The results are represented by the blue curves in \autoref{fig:traces}. Focusing first on the interval around the alignment pulse, we note that for \ce{Li2}(\triplet), \ce{Na2}(\triplet), \ce{Na2}(\singlet) and \ce{K2}(\triplet), the agreement between the measured and the calculated \cost$(t)$ is very good. In terms of peak alignment, we find experimentally that for \ce{Li2}(\triplet), the maximum \cost{} is 0.93, for \ce{K2}(\triplet) it is 0.92, and for \ce{Na2}(\triplet) it is 0.80. The calculation gives essentially the same values. The three different maximum degrees of alignment are ascribed to the different polarizability anisotropies of the dimers; \ce{Li2}(\triplet): $\Delta\alpha=65.7$~{\AA}$^3$, \ce{Na2}(\triplet): $\Delta\alpha=31.1$~{\AA}$^3$, \ce{K2}(\triplet): $\Delta\alpha=68.5$~{\AA}$^3$; and the different peak intensities of the alignment pulse (annotated on each panel of \autoref{fig:traces}).

We point out that in the \ce{Li2}(\triplet) case, $\cost=0.93$  is obtained for $I_\text{0}$ = 22 GW/cm$^2$. In comparison, the same degree of alignment for \ce{I2} molecules inside helium droplets was obtained for $I_\text{align} = 650$ GW/cm$^2$~\cite{shepperson_strongly_2017}. The laser pulse duration and shape in the two experiments were not identical, so a direct quantitative comparison is not meaningful. Yet, the fact that \ce{Li2} can be aligned to the same high value as \ce{I2}, but at an intensity, which is less than 1/20 of the value needed for \ce{I2}, illustrates how the large polarizability anisotropy of alkali dimers enables very efficient alignment at most moderate intensities.

%In addition to the large polarizability anisotropies possessed by the Ak$_2$ dimers, we attribute the high degrees of alignment to a lack of interaction with the helium environment: In the previous experiments where the dimers have been kicked short non-resonant pulses, the dimers are immediately sent into an out-of-equilibrium state, whereby the helium bath can dissipate the excess energy and thermalize the rotors back to their thermal equilibrium. In contrast, in the present experiments, (most of) the dimers are \textit{adiabatically} aligned and are therefore continuously in thermal equilibrium with the droplet, and hence no energy will be dissipated, allowing the aligning laser to populate (in the basis of field-free eigenstates) high $J$ states without dissipation, a necessity to achieve strong alignment.

For \ce{K2}(\singlet), \ce{Rb2}(\triplet) and \ce{Rb2}(\singlet), the calculated and measured \cost$(t)$ both follow the pulse envelope, but the measured degree of alignment falls significantly below the calculated one. We attribute this deviation to absorption of photons from the alignment pulse, leading to electronic excitation of the dimers and their subsequent dissociation. Such a process will be most efficient in the region of the laser focus where the intensity is highest. This dissociates the molecules that would otherwise have been most strongly aligned and thereby causes a reduction of \cost{}. %For these rotors in particular, we also note that the dynamics are not strictly adiabatic, and we can therefore also expect some decrease in the expected degree of alignment due to thermalization with the environment. 

\begin{figure}
  \includegraphics[width=0.5\textwidth]{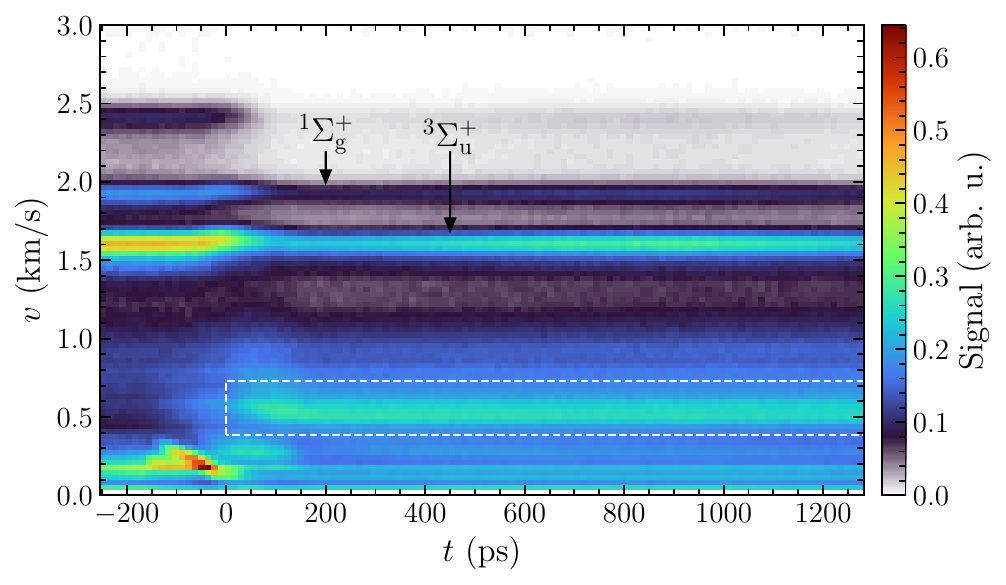}
  \caption{
    Time-dependent radial velocity distribution of Rb$^+$ ions.
    The channels corresponding to Coulomb explosion of Rb$_2$ (\triplet) and Rb$_2$ (\singlet) are denoted with arrows.
    Additional low-energy channels that form during the alignment pulse are indicated by the full and dashed boxes.
  }\label{fig:radial_distribution}
\end{figure}

To support our explanation, \autoref{fig:radial_distribution} shows the time-dependent distribution of the radial velocity, $v$,{} (in the detector plane) of the \ce{Rb+} ions. The signals centered at $v\sim1.6$ and $\sim1.9$ km/s come from the ions created by Coulomb explosion of \ce{Rb2}(\triplet) and \ce{Rb2}(\singlet), respectively. During the alignment pulse, these signals decrease, and simultaneously a new signal, centered at $v\sim0.5$ km/s, appears. We ascribe this signal to two-photon absorption of \ce{Rb2}(\triplet), subsequent dissociation into a pair of \ce{Rb}(5s) and \ce{Rb}(5p) atoms, and then ionization of the fragment atoms by the probe pulse. Energy conservation implies that the velocity of each of the \ce{Rb} fragments is $\sim0.6$ km/s. If both \ce{Rb} atoms are ionized, their final velocities will increase a bit due to the mutual electrostatic repulsion of the two \ce{Rb+} ions. As \autoref{fig:radial_distribution} shows, this is only the case at early times ($\sim$ 50 -- 100 ps ). At longer times, the \ce{Rb} atoms have moved so far apart when they are ionized that the Coulomb energy of a possible \ce{Rb+} ion pair is negligible compared to the dissociation energy.

The reason that the alignment laser pulse induces dissociation of \ce{K2}(\singlet), \ce{Rb2}(\triplet) and \ce{Rb2}(\singlet) is, we believe, resonant enhancement of the two-photon process caused by the particular electronic level structure of these dimers. In terms of creating the best possible alignment, it is an unwanted effect, but we expect that it can be eliminated by shifting the wavelength of the alignment pulse more to the infrared, for instance to around 1800 nm.

Next, we comment on the alignment dynamics after the pulse is turned off. On each panel in \autoref{fig:traces}, we have annotated the value of $1/4B_\text{He}$, where $B_\text{He}$ is the effective rotational constant of the dimer on the droplet surface expressed in units of Hz. For \ce{Na2} and \ce{K2} in either of the quantum states and for \ce{Rb2}(\singlet), $B_\text{He}$ is known from Ref.~\cite{kristensen2025nonadiabatic}. For \ce{Rb2}(\triplet), $B_\text{He}$ is essentially identical to the gas-phase rotational constant\cite{guillon_theoretical_2011} and for \ce{Li2}(\triplet), we determined $B_\text{He}$ = 5.25 GHz in an independent experiment. The quantity $1/4B_\text{He}$ is the slowest rotational response of the dimers on the surface when they are approximated as 2D rotors~\cite{kranabetter2023nonadiabatic,kristensen2025nonadiabatic}. Its value compared to that of the alignment pulse duration, $\tau_\text{align}$, indicates the adiabaticity of the alignment dynamics. In particular, $1/4B_\text{He}~<~\tau_\text{align}$ points to adiabatic behavior, i.e. the dimers return from pendular states, characterizing the quantum states during the pulse, to the original stationary rotational eigenstates after the pulse. As a result, there is no post-pulse dynamics. The adiabatic criterion is fulfilled for \ce{Li2}(\triplet), \ce{Na2}(\singlet) and \ce{K2}(\singlet) and indeed for these species, \cost{} stays constant at 0.50 after the pulse, which is also in excellent agreement with the simulations. For \ce{Na2}(\triplet), \ce{K2}(\triplet) and \ce{Rb2}(\singlet), $1/4B_\text{He}~>~\tau_\text{align}$, and here, \cost$(t)$ exhibits a periodic structure after the pulse is turned off. The structure is due to the dimer being left in a coherent superposition of rotational eigenstates, similar to that observed for molecules inside helium droplets~\cite{shepperson_observation_2018}. Again, the experimental results agree very well with the calculated \cost$(t)$. Note that there is no post-pulse dynamics for \ce{Rb2}(\triplet) although it is a slow rotor. The lack of revival structures is in accordance with the results of complementary nonadiabatic alignment studies, where the dynamics were induced by 1 ps pulses~\cite{kristensen2025nonadiabatic}.

\begin{figure}
  \includegraphics[width=0.5\textwidth]{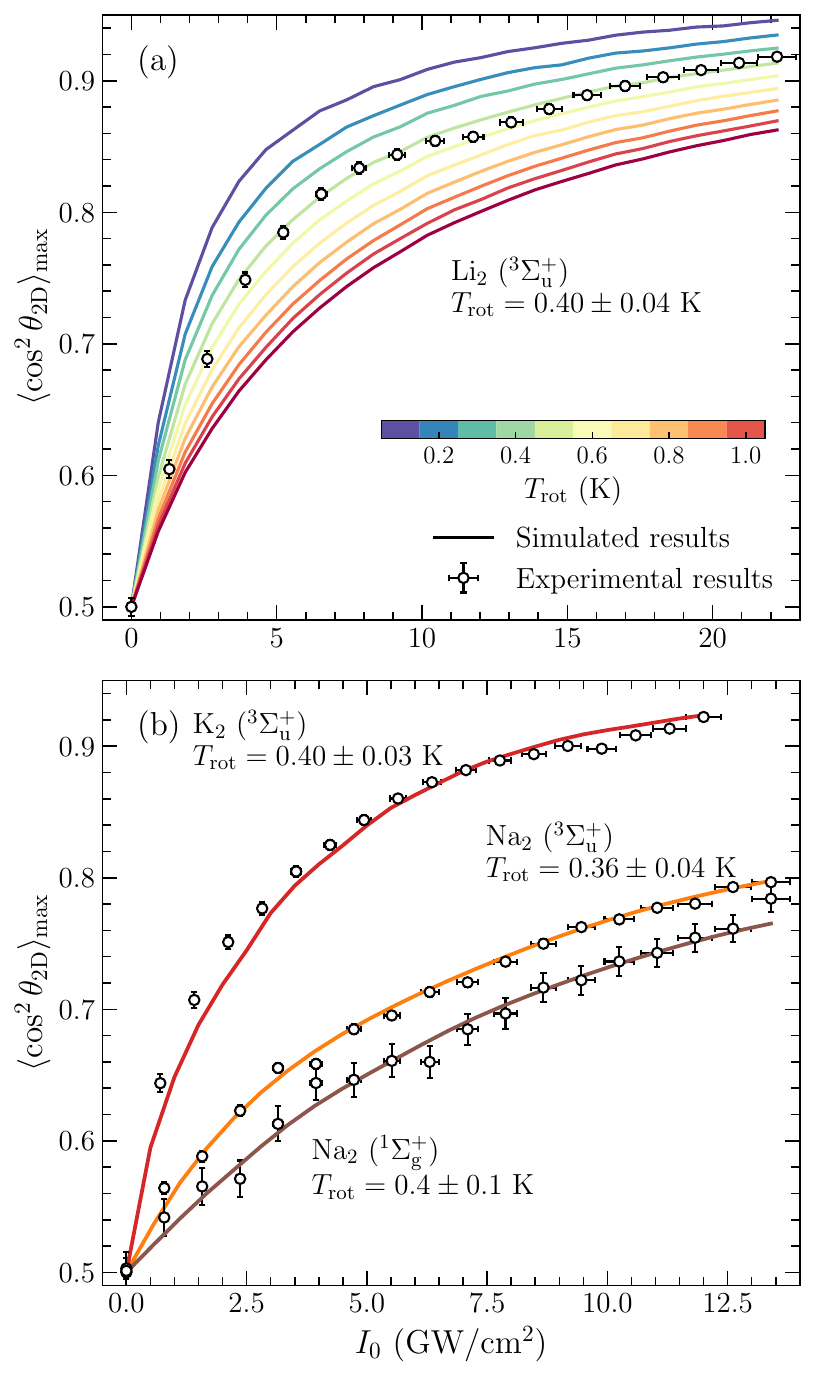}
  \caption{
    (a) Open circles: The experimental maximum degree of alignment $\langle\cos^2\theta_\text{2D}\rangle$ recorded at different values
    of the peak intensity of the alignment laser pulse $I_\text{0}$. The full curves represent the calculated results for a number of different rotational temperatures as indicated by the color.  (b) Open circles: The experimental maximum degree of alignment $\langle\cos^2\theta_\text{2D}\rangle_\text{max}$ recorded at different $I_\text{0}$ for K$_2$(\triplet), Na$_2$(\triplet) and Na$_2$(\singlet). Each of the full curves represents the simulated result for the rotational temperature, annotated on the figure, that provides the best fit to the respective experimental data.
    }\label{fig:temp_estimation}
\end{figure}

Finally, we present the maximum degree of alignment, measured at the peak of the alignment pulse $\langle\cos^2\theta_\text{2D}\rangle_\text{max}$, as a function of laser intensity. Comparing these measurements with calculated values provides a sensitive means of determining the molecular rotational temperature, as demonstrated in previous studies.
In particular, studies of molecules in the interior of helium droplets found a temperature of 0.4 K~\cite{shepperson_strongly_2017,pickering_alignment_2019} in good agreement with the commonly accepted temperature of 0.37 K for the helium environment obtained from rotationally-resolved IR spectroscopy~\cite{grebenev2000,toennies2004superfluid,choi_infrared_2006}. Here, we apply this approach to the alkali dimers, aiming at measuring the temperature of the droplet on the surface, which so far has only been indirectly characterized through spectroscopic measurements~\cite{aubock_triplet_2007}.

The open circles in \autoref{fig:temp_estimation}(a) represent the experimental $\langle\cos^2\theta_\text{2D}\rangle_\text{max}$ values, corrected for non-axial recoil, recorded at the peak position of the alignment pulse for \ce{Li2}(\triplet). The degree of alignment increases monotonically from the initial value of 0.5 without the alignment pulse, to 0.93 at the highest intensity applied. As a reference, we plot the outcome of the calculations, performed at a range of rotational temperatures for the \ce{Li2} dimers. It appears that the measured points agree well with the simulated curve obtained for $T_\text{rot}=0.4$~K. To refine the quantitative comparison between experiment and theory, we fitted the model predictions to the experimental data using orthogonal distance regression~\cite{boggs1989orthogonal}, treating the rotational temperature as the sole adjustable parameter while keeping all other model parameters fixed. The best fit yielded a rotational temperature of $T_\text{rot}=0.40\pm0.04$ K, in good agreement with the 0.37 K value. Noted uncertainty represents the standard error obtained from the fitting routine.

We performed similar measurements for the K$_2$(\triplet), Na$_2$(\triplet) and Na$_2$(\singlet) dimers and the results are displayed in \autoref{fig:temp_estimation}(b). Again, we ran the simulations with $T_\text{rot}$ as the free fitting parameter and the full curves show the best fits for the three dimers. It can be seen that the theoretical curves match the experimental points very well. The temperatures that give the best fits are: $0.40\pm0.03$ K for \ce{K2}(\triplet), $0.36\pm0.04$ K for \ce{Na2}(\triplet) and $0.4\pm0.1$ K for \ce{Na2}(\singlet). In all three cases, the temperature is consistent with the 0.37 K droplet temperature. Thus, we conclude that the rotational degree of freedom of the \ce{Ak2} dimers residing on the surface of helium droplets is in thermal equilibrium with the helium droplet environment, i.e. characterized by a temperature of 0.37 K. As such, our measurements strongly support a longstanding but little explored assumption about doped helium droplets.

\section{\label{Conclusion} Conclusion}

We showed that alkali dimers residing at the surface of helium droplets can be aligned by a 200 ps long laser pulse centered at a wavelength of 1300 nm. For all seven species explored, the alignment dynamics during the turn-on and turn-off of the laser pulse are adiabatic in the sense that the degree of alignment follows the intensity profile of the pulse. For the fastest rotors, \ce{Li2}(\triplet), \ce{Na2}(\singlet) and \ce{K2}(\singlet), the post-pulse dynamics are also adiabatic, meaning that \cost$(t)$ returns to the isotropic value of 0.50 after the pulse. For the slowest rotors, \ce{Na2}(\triplet), \ce{K2}(\triplet) and \ce{Rb2}(\singlet), the post-pulse dynamics are nonadiabatic and exhibit periodic recurrences showing that the turn-off is not sufficiently slow to avoid that the dimers are left in a coherent superposition of rotational states.

For \ce{Li2}(\triplet), \ce{Na2}(\triplet), \ce{Na2}(\singlet) and \ce{K2}(\triplet), the measured \cost$(t)$ agrees very well with \cost$(t)$ obtained from solving the time-dependent rotational Schrödinger equation that includes the alignment-dependent interaction between the dimer and the surface. For the other dimers, the measured degree of alignment is less than the calculated one – an observation that we ascribe to partial dissociation due to resonant two-photon absorption.
In excellent agreement with the simulations, we observe that the 200 ps laser pulse can induce very strong alignment at its peak, for intensites that are more than an order of magnitude smaller than what is used to create similar degrees of alignment for molecules residing inside helium droplets. We ascribe the efficient alignment to the large polarizability anisotropies of the alkali dimers.
Finally, comparison of the measured and calculated intensity-dependent \cost$(t)$ allowed us to determine the temperature of the droplet at the surface using Ak$_2$ dimers as a probe. The results are in agreement with the commonly accepted value of 0.37 K for molecules inside helium droplets.

\section*{\label{Acknowledgments} Acknowledgments}
H.S. acknowledges support from The Villum Foundation through a Villum Investigator Grant No. 25886. We thank Jan Th{\o}gersen for expert help with the optics and the laser system. Emil Hansen thanks Areg Ghazaryan for fruitful discussions regarding the numerical simulations.

\section*{\label{Author_declarations} Author declarations}
\subsection*{Conflict of interest}
The authors have no conflicts to disclose.

\subsection*{Author contributions}

\section*{\label{Data_Availability} Data Availability}
The data that support the findings of this study are available from the corresponding author upon reasonable request.

\section*{References}

\bibliographystyle{apsrev4-2}
\bibliography{bibliography}

\end{document}